\documentclass[aps,prl,reprint,superscriptaddress,amsmath,amssymb,floatfix,nobalancelastpage,longbibliography,nobibnotes]{revtex4-2}

\usepackage{graphicx}
\usepackage{booktabs}
\usepackage{xcolor}
\usepackage{amsfonts}
\usepackage{amssymb}
\usepackage{amsmath}
\usepackage[pdftex]{hyperref}
\hypersetup{colorlinks,
			linkcolor={blue!75!black!80!yellow},
			citecolor={blue!75!black!80!yellow},
			urlcolor={blue!75!black!80!yellow},
			pdfstartview=FitH}
\usepackage{txfonts}
\usepackage{txfontsb}

\usepackage{textcomp}

\newcommand{\hkuPHYaffil}{\footnotesize Department of Physics and HK Institute of Quantum Science and Technology, The University of Hong Kong, Hong Kong, China}
\newcommand{\hkuSKLaffil}{\footnotesize State Key Laboratory of Optical Quantum Materials, The University of Hong Kong, Hong Kong, China}
\newcommand{\hkuEEaffil}{\footnotesize Department of Electrical and Electronic Engineering, The University of Hong Kong, Hong Kong, China}
\newcommand{\hkuNCSLaffil}{\footnotesize New Cornerstone Science Laboratory, Department of Physics, The University of Hong Kong, Hong Kong, China}
\newcommand{\gbaQSCaffil}{\footnotesize Quantum Science Center of Guangdong-Hong Kong-Macao Greater Bay Area, Shenzhen, China}
\newcommand{\hkuSIRIaffil}{\footnotesize Materials Innovation Institute for Life Sciences and Energy (MILES), HKU-SIRI, Shenzhen, China}

\begin{document}

\title{Topological charges of spatiotemporal bound states in the continuum}

\author{Jiajun Li}
\thanks{J.~L. and Y.~S. contributed equally to this work.}
\affiliation{\hkuPHYaffil}
\affiliation{\hkuSKLaffil}
\affiliation{\hkuNCSLaffil}

\author{Yixin Sha}
\thanks{J.~L. and Y.~S. contributed equally to this work.}
\affiliation{\hkuPHYaffil}
\affiliation{\hkuSKLaffil}

\author{Ruichuan Zhang}
\affiliation{\hkuPHYaffil}
\affiliation{\hkuSKLaffil}

\author{Yi Yang}
\email{yiyg@hku.hk}
\affiliation{\hkuPHYaffil}
\affiliation{\hkuSKLaffil}
\affiliation{\gbaQSCaffil}

\author{Shuang Zhang}
\email{shuzhang@hku.hk}
\affiliation{\hkuPHYaffil}
\affiliation{\hkuSKLaffil}
\affiliation{\hkuNCSLaffil}
\affiliation{\hkuEEaffil}
\affiliation{\gbaQSCaffil}
\affiliation{\hkuSIRIaffil}

\begin{abstract}
In a periodically driven photonic crystal slab, we investigate the radiation topology of a Floquet resonance that evolves from a symmetry-protected bound state in the continuum. Starting from a symmetry-protected resonance, choosing the spatial modulation profile controls whether sidebands carry common or alternating polarization winding, splits the carrier vortex into chiral half charges, and governs the scaling of carrier and sideband radiative quality factors with modulation amplitude. At fixed spatial symmetry, introducing a second temporal harmonic reduces the combined spatiotemporal symmetry, opening interfering frequency-conversion channels that reorganize sideband polarization singularities. Unified by spatiotemporal selection rules and local far-field expansions, these mechanisms enable dynamic control of polarization topology and out-of-plane leakage across harmonics at fixed geometry.
\end{abstract}

\maketitle

\medskip\noindent\textit{Introduction.}---
Bound states in the continuum (BICs) are localized modes embedded in a radiation continuum but decoupled from its open channels~\cite{vonNeumann1929,Marinica2008,Bulgakov2008,Plotnik2011,Hsu2013,Hsu2016,KoshelevReview2019,KangReview2023}. In photonic slabs, this decoupling can arise from symmetry mismatch or destructive interference~\cite{Fan2002,Lee2012,FriedrichWintgen1985,Yang2014,Gao2016}. In momentum space, the radiation zeros associated with photonic BICs can act as centers of polarization vortices with quantized winding, linking radiative decoupling to the topology of the surrounding far-field polarization~\cite{Zhen2014,Bulgakov2017,Zhang2018,Doeleman2018,LiuReview2021,Liu2022,ZhangLu2025,ZhangLu2026}.
Changing structural parameters or symmetry can tune radiative coupling~\cite{ZhangChiralScience2022} and reorganize these polarization fields through the generation, splitting, and merging of BICs~\cite{Jin2019,Kang2022Merging} and their chiral half charges~\cite{Liu2019,Ye2020,Yoda2020,Yin2020,Zeng2021,WangX2023,ChiangChern2025}. This spatial manipulation of far-field polarization motivates asking whether time-varying photonics~\cite{Sounas2017,Shaltout2019,Galiffi2022,YinFloquetReview2022,YuTimeVaryingReview2026} can be utilized for controlling polarization topology.

Temporal modulation has extended the concept of BICs to the time domain, where temporally localized states emerge within a continuum of wavenumbers~\cite{Schiller2024,Manzoor2026}, and to quasibound rings in the momentum space of photonic time crystals~\cite{Qin2026QuasiBRIC}. Periodic temporal modulation couples frequency components~\cite{Galiffi2026} into common Floquet eigenstates~\cite{LustigPTCReview2023,SahaPTCReview2023,Asgari2024} and can support Floquet BICs~\cite{DellaValle2014,Zhu2020,LiFloquet2022,ZhaoFloquetBIC2025}. Their quasifrequencies lie within a scattering continuum, yet their outgoing radiation amplitudes vanish in every open channel, a decoupling that can arise through destructive interference~\cite{Longhi2013,Boretz2014,Guthmann2026,Zhao2026PSTC}. In a periodically modulated photonic slab, spatiotemporal symmetry~\cite{Neufeld2019,Lerner2023,Camacho2026} further constrains the outgoing amplitudes in these channels by selecting which harmonics can radiate and with what polarization. The spatial symmetry of the permittivity profile can be changed transiently by optical pumping, thereby tuning a mode's coupling to the far field at fixed geometry. Calculations and ultrafast pump-probe experiments show that such tuning can make a dark mode visible in the spectrum~\cite{Crotti2025,Berte2025} or narrow the linewidth of an existing resonance~\cite{YangQBoost2024,Aigner2025}. Such measurements have also revealed the suppression of existing resonances~\cite{Tan2021}, transient changes in the polarization~\cite{Crotti2024}, and optical frequency conversion~\cite{Karl2020,Shilkin2026}.
Moreover, recent studies~\cite{He2019,JinFloquetChern2025} extend to a topological perspective where periodically driven nonlinear PhCs can hybridize photonic bands and open Floquet Chern gaps, realizing band topology in the quasienergy spectrum. This calls for the study of a distinct form of topology: the polarization texture of the radiated fields carried by the Floquet bands themselves.

To this end, we establish a theory of radiation topology of spatiotemporal BICs, elucidating how spatiotemporal modulation creates, constrains, and transfers polarization singularities among the far fields of different frequency sidebands. In an open slab, a single Floquet resonance can radiate into multiple sidebands, each with its own momentum-dependent polarization texture. All cases in the $C_{6v}$ PhC slab start from the same symmetry-protected $B_1$ BIC at $\Gamma$, assigned to the carrier harmonic ($m=0$). We follow the Floquet branch continuously connected to this mode as we vary the spatial modulation profile and temporal waveform independently. By combining spatiotemporal selection rules, frequency-conversion pathways, and local far-field expansions, we show how modulation reorganizes on-band polarization singularities and links their topological charges across sidebands through the combined spatiotemporal symmetry of the slab.

\begin{figure}[t]
    \centering
    \includegraphics[width=86mm]{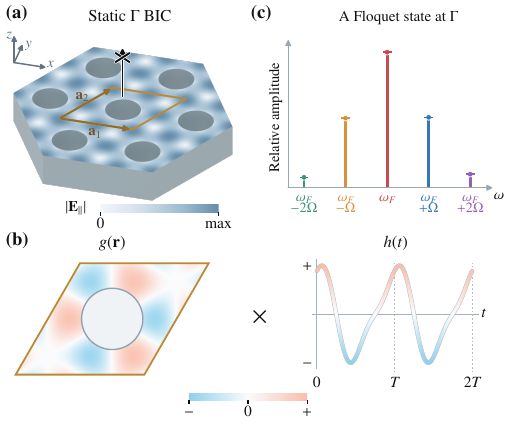}
    \caption{\textbf{From a static BIC to a Floquet resonance.}
    (a) Static $B_1$ BIC at $\Gamma$ in the $C_{6v}$ PhC slab.
    The color scale shows the magnitude of the in-plane electric field,
    $|\mathbf E_{\parallel}|$.
    (b) Spatial profile of the $B_1$ modulation, normalized for display, and a schematic illustration of a general periodic waveform $h(t)$.
    (c) Harmonic composition at $\Gamma$ for single-tone $B_1$ modulation, with frequencies $\omega_{\mathrm F}+m\Omega$ and relative internal-field amplitudes displayed on a logarithmic scale.}
    \label{fig:1}
\end{figure}

\medskip\noindent\textit{Floquet framework and radiation channels.}---
We consider the $C_{6v}$ PhC slab of Ref.~\cite{Kang2022Merging}, immersed in a homogeneous liquid. The slab is $340\,\mathrm{nm}$ thick and contains a triangular lattice of circular holes with diameter $160\,\mathrm{nm}$ and lattice constant $a=336\,\mathrm{nm}$. The refractive indices of the slab and liquid are $2.02$ and $1.46$, respectively. We focus on the TE-like band of the unmodulated slab with in-plane electric field $(E_x,E_y)$. This band hosts a symmetry-protected $B_1$ BIC at $\Gamma$, whose in-plane electric-field magnitude is shown in Fig.~\ref{fig:1}(a). We now introduce a periodic permittivity modulation,
\begin{equation}
\varepsilon(\mathbf r,t)
=
\varepsilon^{(0)}(\mathbf r)
+
\eta\,g(\mathbf r)h(t),
\label{eq:modulation}
\end{equation}
where $\varepsilon^{(0)}$ is the unmodulated permittivity, $\eta$ controls the modulation strength, and $h(t)$ is a real, dimensionless periodic waveform with $h(t+T)=h(t)$ and $\Omega=2\pi/T$. The spatial profile $g(\mathbf r)$ [see an example in Fig.~\ref{fig:1}(b)] preserves the lattice periodicity and vanishes in the holes and surrounding liquid. Fig.~\ref{fig:1}(b) shows a normalized $B_1$ spatial modulation profile.

\begin{figure}[t]
    \centering
    \includegraphics[width=86mm]{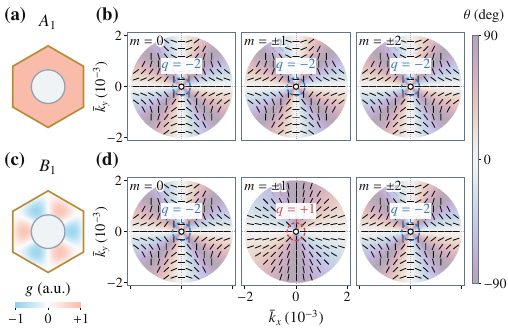}
    \caption{\textbf{Spatiotemporal selection rules in harmonic-resolved
    far-field polarization.}
    (a),(c) Spatial profiles of the $A_1$ and $B_1$ modulations in the hexagonal Wigner--Seitz cell.
    (b),(d) Corresponding calculated near-$\Gamma$ polarization textures of the zeroth-order outgoing field, with columns for $m=0,\pm1,\pm2$.
    Each sideband pair has the same winding number.
    Background colors show the polarization-axis angle $\theta$, and black symbols depict the local polarization states.
    Open circles mark the central polarization singularities. Dashed loops enclose the radiation zeros and indicate their winding numbers $q$.
    }
    \label{fig:2}
\end{figure}

\begin{figure*}[t]
    \centering
    \includegraphics[width=162mm]{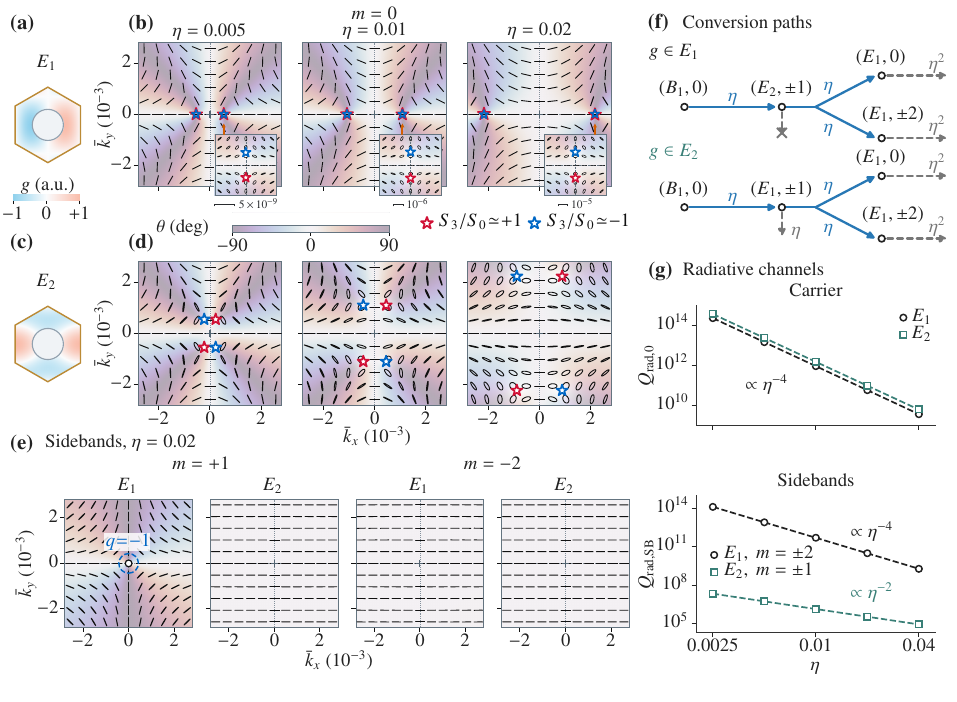}
    \caption{\textbf{Spatial control of carrier polarization and sideband radiation.}
    (a),(c) Spatial profiles of the fixed $E_1$ and $E_2$ modulations, respectively.
    (b),(d) Corresponding carrier ($m=0$) polarization textures for $\eta=0.005$, $0.01$, and $0.02$, from left to right.
    Red and blue stars mark \ensuremath{C} points with normalized Stokes parameter $S_3/S_0=+1$ and $-1$, respectively.
    Insets in (b) enlarge the pairs at $k_x>0$.
    (e) Polarization textures of the $m=+1$ and $m=-2$ sidebands at $\eta=0.02$.
    Background colors and polarization symbols in (b),(d),(e), together with the circle and dashed loop in (e), follow the conventions in Fig.~\ref{fig:2}; the central zero of the $m=+1$ sideband under $E_1$ modulation has $q=-1$.
    (f) Leading conversion paths at $\Gamma$ for the two modulation profiles. Nodes specify the $C_{6v}$ representation and harmonic index. Solid arrows denote modulation-induced frequency conversion. Dashed arrows indicate coupling to zeroth-order radiation channels, with labels giving the leading radiation-amplitude order in $\eta$; the crossed outlet marks symmetry-forbidden radiation.
    (g) Radiative quality factors for the carrier, $Q_{\mathrm{rad},0}$ (top), and the first radiating sideband pair, $Q_{\mathrm{rad},\mathrm{SB}}$ (bottom): $m=\pm2$ for $E_1$ modulation and $m=\pm1$ for $E_2$ modulation.
    }
    \label{fig:3}
\end{figure*}

\begin{figure*}[tp]
    \pdfrunninglinkoff
    \centering
    \includegraphics[width=162mm]{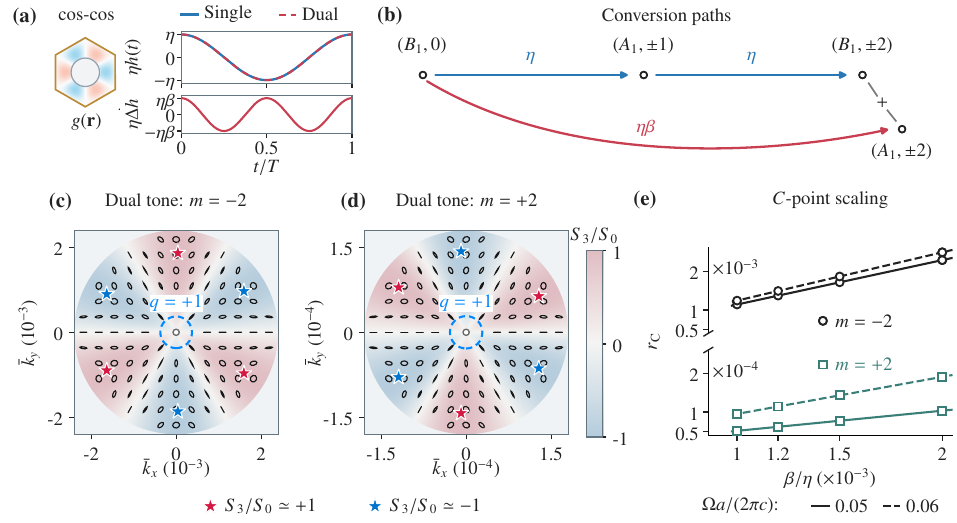}
    \caption{\textbf{Temporal control through competing conversion paths.}
    (a) Fixed $B_1$ spatial profile and single-tone and two-tone waveforms $\eta h(t)$, with the added component $\eta\Delta h(t)=\eta\beta\cos(2\Omega t)$ below.
    (b) Sequential conversion driven by $\Omega$ (blue) and direct conversion driven by $2\Omega$ (red), with leading factors $\eta^2$ and $\eta\beta$, respectively.
    Node labels follow Fig.~\ref{fig:3}(f).
    The two paths contribute coherently to each second sideband.
    (c),(d) Near-$\Gamma$ polarization textures under two-tone modulation for $m=-2$ and $m=+2$, respectively.
    Background colors show the normalized Stokes parameter $S_3/S_0$; polarization symbols and stars follow Fig.~\ref{fig:3}.
    The circles and dashed loops follow Fig.~\ref{fig:2}, marking the central radiation zero with $q=+1$.
    (e) \ensuremath{C}-point radius $r_{\mathrm C}$ versus $|\beta/\eta|$ for the indicated sidebands and modulation frequencies.}
    \label{fig:4}
    \pdfrunninglinkon
\end{figure*}

We expand the electric field as $\mathbf E(\mathbf r,t)=\sum_m\mathbf E_m(\mathbf r)e^{i(\omega_{\mathrm F}+m\Omega)t}$, where $\omega_{\mathrm F}$ is the generally complex quasifrequency obtained from the coupled three-dimensional finite-element eigenproblem. For the polarization maps in Figs.~\ref{fig:2}--\ref{fig:4}, we retain harmonics $m=-3,\ldots,+3$.
We first consider single-tone modulation, $h(t)=\cos(\Omega t)$, which couples adjacent harmonic orders. We follow the branch continuously connected to the static BIC and label its parent harmonic by $m=0$. Fig.~\ref{fig:1}(c) illustrates its harmonic composition.

We take the $x$ axis along the primitive lattice vector $\mathbf a_1$ and the $z$ axis along the upward slab normal, with $y$ completing a right-handed coordinate system.
For harmonic $m$, we denote the $x$ and $y$ components of the upward zeroth-order outgoing electric field by $\mathbf d_m(\mathbf k_\parallel)=(d_{m,x},d_{m,y})^{\mathsf T}$.
All harmonics share a common normalization set by the root-mean-square carrier electric field within the slab. For the five harmonics $m=-2,\ldots,+2$ shown here, higher diffraction orders are evanescent in the surrounding liquid. At $\Gamma$, the two transverse polarizations transform as the in-plane vector components $(x,y)$, which span the $E_1$ representation of $C_{6v}$. A harmonic field can therefore couple to these radiation channels only through its $E_1$ component. To obtain the Jones amplitudes, we project the outgoing field onto the transverse basis formed by rotating the $x$ and $y$ axes through the smallest rotation that takes $\hat{\mathbf z}$ to the propagation direction. We extend this projection to complex frequencies on the outgoing branch without conjugating the basis vectors. To obtain the near-$\Gamma$ polarization textures, we fit their momentum dependence using symmetry-constrained expansions. The polarization maps use the dimensionless in-plane wave vector $\bar{\mathbf k}_\parallel=a\mathbf k_\parallel/(2\pi)$.

\medskip\noindent\textit{Symmetry and polarization winding of Floquet harmonics.}---
We first identify the spatial and temporal transformations that leave the modulated permittivity invariant. A time translation contributes a harmonic-dependent phase, as in dynamical-symmetry selection rules~\cite{Neufeld2019}. For the Floquet branch evolving from the parent BIC, we connect the resulting harmonic symmetries to the slab's radiation channels and the leading momentum dependence of the far field. Let $\widehat D_R$ act on a vector field as $(\widehat D_R\mathbf v)(\mathbf r)=R\mathbf v(R^{-1}\mathbf r)$. We write $(R\,\vert\,\tau_R)$ for a spatial transformation $R$ combined with a time translation by $\tau_R$. This operation is a symmetry when $\varepsilon(R^{-1}\mathbf r,t+\tau_R)=\varepsilon(\mathbf r,t)$. At $\Gamma$, the periodic part of a Floquet mode, $\mathbf u(\mathbf r,t)=\sum_m\mathbf E_m(\mathbf r)e^{im\Omega t}$, can be chosen to satisfy $\widehat D_R\mathbf u(\mathbf r,t+\tau_R)=\lambda_R\mathbf u(\mathbf r,t)$. Each harmonic then obeys
\begin{equation}
\widehat D_R\mathbf E_m
=
\lambda_R e^{-im\Omega\tau_R}\mathbf E_m.
\label{eq:dynamical_symmetry}
\end{equation}
Here $\lambda_R$ is the symmetry eigenvalue of the periodic Floquet field, inherited from the parent $B_1$ mode on the branch considered. A purely spatial operation imposes the same transformation eigenvalue on all harmonics, whereas a combined operation can produce harmonic-dependent eigenvalues through the time-translation phase.

We label the fields and modulation profiles by irreducible representations (irreps) of the unmodulated $C_{6v}$ slab. Here $A_1$ is fully symmetric, while $B_1$ changes sign under a $60^\circ$ rotation and is even under reflection across the chosen $xz$ plane. The two-dimensional irreps $E_1$ and $E_2$ transform like $(x,y)$ and $(x^2-y^2,2xy)$, respectively.

In static PhC slabs, the symmetry of an in-plane structural perturbation determines which free-space polarizations can couple to a given symmetry-protected BIC~\cite{Overvig2020}. We extend this spatial classification to the temporal coupling between harmonics of the same Floquet mode. For each pair of harmonic orders connected by the temporal waveform, the spatial modulation profile selects the allowed output representations for a given input through the direct-product rule:
\begin{equation}
\Gamma_{\mathrm{out}}\subset\Gamma_g\otimes\Gamma_{\mathrm{in}},
\label{eq:spatial_selection_rule}
\end{equation}
where $\Gamma_{\mathrm{in}}$, $\Gamma_{\mathrm{out}}$, and $\Gamma_g$ denote the irreps of the input field, output field, and spatial modulation profile, respectively. To trace the paths in Figs.~\ref{fig:2}--\ref{fig:4}, we start in the $B_1$ row of Table~\ref{tab:coupling} at $m=0$. The columns whose entries contain $\Gamma_g$ give the allowed output irreps.

We characterize polarization singularities in harmonic $m$ by $q_m=(2\pi)^{-1}\oint_{\mathcal C}d\theta_m$, where $\theta_m$ is the polarization-axis angle and $\mathcal C$ is a counterclockwise loop enclosing the singularity or singularities of interest, with the axis defined along the loop~\cite{Zhen2014,Liu2019}. We first consider the $A_1$ modulation in Fig.~\ref{fig:2}(a). According to Table~\ref{tab:coupling}, this profile preserves $B_1$ symmetry at every conversion step. It is uniform within the slab material and preserves $(C_6\,\vert\,0)$ and the mirror symmetries of the static slab. Each harmonic therefore retains the $B_1$ symmetry at $\Gamma$, in agreement with Eq.~\eqref{eq:dynamical_symmetry} for $\tau_R=0$. All five harmonics from $m=-2$ to $+2$ exhibit the same polarization vortex at $\Gamma$ with winding number $q=-2$, as illustrated by the three representative maps in Fig.~\ref{fig:2}(b).

\begin{table}[t]
    \centering
    \renewcommand{\arraystretch}{1.12}
    \begin{tabular*}{\columnwidth}
    {@{\extracolsep{\fill}}ccccc@{}}
    \toprule
    $\Gamma_{\mathrm{in}}\backslash\Gamma_{\mathrm{out}}$
    & $A_1$ & $B_1$ & $E_1$ & $E_2$ \\
    \midrule
    $A_1$ & $A_1$ & $B_1$ & $E_1$ & $E_2$ \\
    $B_1$ & $B_1$ & $A_1$ & $E_2$ & $E_1$ \\
    $E_1$ & $E_1$ & $E_2$ & $A_1,E_2$ & $B_1,E_1$ \\
    $E_2$ & $E_2$ & $E_1$ & $B_1,E_1$ & $A_1,E_2$ \\
    \bottomrule
    \end{tabular*}
    \caption{Symmetry-allowed single-step couplings at $\Gamma$,
    restricted to the field and modulation representations shown.
    Rows and columns label the incoming and outgoing field irreps.
    Each entry gives the allowed modulation irreps $\Gamma_g$ within
    $\{A_1,B_1,E_1,E_2\}$, satisfying
    $\Gamma_{\mathrm{out}}\subset\Gamma_g\otimes\Gamma_{\mathrm{in}}$.
    Commas indicate alternatives. The irrep generated in an intermediate sideband selects the input row for the next step. An allowed coupling can vanish for a particular modulation profile.}
    \label{tab:coupling}
\end{table}

The profile in Fig.~\ref{fig:2}(c) has the same $B_1$ symmetry as the parent BIC. Two successive conversions give $B_1\rightarrow A_1\rightarrow B_1$ [Table~\ref{tab:coupling}]. A $60^\circ$ rotation reverses the spatial profile, while a half-period time translation reverses the temporal factor. The two sign changes compensate, so the driven structure obeys the combined symmetry $(C_6\,\vert\,T/2)$, whose time-translation part contributes the harmonic-dependent factor $(-1)^m$. On the branch evolving from the static BIC, Eq.~\eqref{eq:dynamical_symmetry} therefore gives a $60^\circ$ rotation eigenvalue of $-1$ for even harmonics and $+1$ for odd harmonics at $\Gamma$. Reflection across the $xz$ plane also leaves the modulation unchanged, so all harmonics retain the even mirror parity of the parent mode. These rotation and reflection eigenvalues give $\Gamma_{2m}=B_1$ and $\Gamma_{2m+1}=A_1$. The same even--odd symmetry assignment holds for any temporal waveform satisfying $h(t+T/2)=-h(t)$, including waveforms containing only odd temporal Fourier components.

In the local expansions below, we express $k_x$ and $k_y$ in units of $2\pi/a$. Near $\Gamma$, the leading symmetry-allowed far fields are proportional to the momentum-space basis functions
\begin{equation}
\begin{aligned}
\mathbf f_{B_1}^{(2)}(\mathbf k_\parallel)&=(k_x^2-k_y^2,-2k_xk_y)^{\mathsf T},\\
\mathbf f_{A_1}^{(1)}(\mathbf k_\parallel)&=(k_x,k_y)^{\mathsf T}.
\end{aligned}
\label{eq:local_far_fields}
\end{equation}
The subscripts of $\mathbf f$ label the irreducible representations, and the superscripts denote momentum degree. The even and odd harmonics are proportional to $\mathbf f_{B_1}^{(2)}$ and $\mathbf f_{A_1}^{(1)}$, respectively, with harmonic-dependent complex amplitudes. For nonzero leading coefficients, the even harmonics have $q=-2$, whereas the odd harmonics have $q=+1$, as seen in the polarization textures in Fig.~\ref{fig:2}(d). Neither representation matches the $E_1$ symmetry of the zeroth-order radiation channels at $\Gamma$, so emission into these channels remains forbidden. Thus, switching between the $A_1$ and $B_1$ profiles changes the winding of the odd harmonics but leaves the carrier's central $q=-2$ singularity intact.

\medskip\noindent\textit{Spatial control of carrier polarization and sideband radiation.}---
We next study how the carrier singularity gets modified when the modulation profiles belong to other irreducible representations. We consider fixed spatial profiles from the $E_1$ and $E_2$ representations [Figs.~\ref{fig:3}(a) and \ref{fig:3}(c)], while retaining the same slab and the single-tone temporal waveform $h(t)=\cos(\Omega t)$. Both modulations split the central carrier polarization singularity into chiral half charges denoted as \ensuremath{C} points, where one circular component of the far field vanishes while the other remains nonzero, giving circular polarization [Figs.~\ref{fig:3}(b) and \ref{fig:3}(d)]. Their trajectory away from $\Gamma$ as $\eta$ increases is most clearly displayed for the $E_2$ profile in Fig.~\ref{fig:3}(d). For the $E_1$ profile, closely spaced \ensuremath{C} points of opposite handedness occur on each side of $\Gamma$, and the insets in Fig.~\ref{fig:3}(b) show the pair at $k_x>0$ on enlarged momentum scales.

The two profiles obey different symmetries $(C_{2}\,\vert\,T/2)$ for $E_1$ modulation and $(C_{2}\,\vert\,0)$ for $E_2$ modulation. For the carrier, $m=0$, the time-translation factor in Eq.~\eqref{eq:dynamical_symmetry} is unity, so both operations impose the same $C_2$ eigenvalue of $-1$, compatible with the zeroth-order radiation channels at $\Gamma$. In Fig.~\ref{fig:3}(f), the $B_1$ row of Table~\ref{tab:coupling} gives a dark $E_2$ component at $m=\pm1$ for $E_1$ modulation and a radiating $E_1$ component for $E_2$ modulation. The $E_2$ and $E_1$ rows then allow $E_1$ at both $m=0$ and $m=\pm2$. The return paths $0\rightarrow\pm1\rightarrow0$ give the leading radiative correction to the carrier. Near $\Gamma$, the resulting far field has the leading-order form:
\begin{equation}
\mathbf d_0(\mathbf k_\parallel;\alpha) = a_{0,B_1}\mathbf f_{B_1}^{(2)}(\mathbf k_\parallel) +\eta^2\mathbf b_\alpha+\cdots,
\label{eq:carrier_far_field}
\end{equation}
where $\alpha=E_1,E_2$ labels the spatial modulation profile, $a_{0,B_1}$ is the quadratic far-field coefficient of the unmodulated parent mode, and $\mathbf b_\alpha$ is the complex vector coefficient of the second-order return paths. Both profiles enter at order $\eta^2$, while their different coefficients $\mathbf b_\alpha$ set the different splitting scales seen in Figs.~\ref{fig:3}(b) and \ref{fig:3}(d).

To the order retained in Eq.~\eqref{eq:carrier_far_field}, the circular components of the outgoing carrier field are $d_{0,\pm}\simeq(d_{0,x}\pm i d_{0,y})/\sqrt{2}$. Thus $d_{0,\pm}(\mathbf k_\parallel;\alpha)\simeq\frac{a_{0,B_1}}{\sqrt{2}}(k_x\mp i k_y)^2+\eta^2 b_{\alpha,\pm}$, with $b_{\alpha,\pm}=(b_{\alpha,x}\pm i b_{\alpha,y})/\sqrt{2}$. In the near-$\Gamma$ region shown, the separated zeros form two inversion-related pairs of \ensuremath{C} points, each carrying charge $q=-1/2$. Their total charge is $-2$, preserving the parent winding on an enclosing contour. The balance between the quadratic momentum dependence and the second-order modulation amplitude gives $|\mathbf k_{\mathrm C}|\propto|\eta|$ in the weak-modulation limit, while the complex ratios $b_{\alpha,\pm}/a_{0,B_1}$ determine the directions and separations of the zeros.

For the sidebands, the time-translation phase distinguishes the two profiles. Eq.~\eqref{eq:dynamical_symmetry} gives $\widehat D_{C_2}\mathbf E_m=(-1)^{m+1}\mathbf E_m$ under $E_1$ modulation, whereas $\widehat D_{C_2}\mathbf E_m=-\mathbf E_m$ under $E_2$ modulation. Odd harmonics are therefore forbidden from coupling to the zeroth-order radiation channels at $\Gamma$ under $E_1$ modulation, while the retained $C_2$ symmetry does not forbid this coupling under $E_2$ modulation. In Fig.~\ref{fig:3}(e), the $m=+1$ sideband under $E_1$ modulation retains a central radiation zero. Its leading far field is linear in momentum, and the polarization axis winds once clockwise as the momentum encircles $\Gamma$ counterclockwise $(q=-1)$. For $m=+1$ under $E_2$ modulation and $m=-2$ under either profile, the far field has a nonzero constant term at $\Gamma$. This term sets the local polarization in each case, giving the three maps their nearly uniform appearance near $\Gamma$. As shown in Fig.~\ref{fig:3}(f), one conversion step takes the $B_1$ parent to a dark $E_2$ component under $E_1$ modulation, or to a radiating $E_1$ component under $E_2$ modulation.

These conversion orders determine the modulation dependence of the carrier and sideband radiative quality factors [Fig.~\ref{fig:3}(g)]. We use $Q_{\mathrm{rad}}=(\operatorname{Re}\omega_{\mathrm F})U/P$, where $U$ is the stored energy of the periodic part of the Floquet field, averaged over one period and including all retained harmonics and $P$ is the power radiated into both half-spaces by the carrier or by the two sidebands of the selected pair. At $\Gamma$, the carrier radiative quality factor scales as $Q_{\mathrm{rad},0}\propto\eta^{-4}$ for both profiles, consistent with a radiation amplitude beginning at second order. For the first radiating sideband pairs, $Q_{\mathrm{rad},\mathrm{SB}}\propto\eta^{-4}$ for $m=\pm2$ under $E_1$ modulation, and $Q_{\mathrm{rad},\mathrm{SB}}\propto\eta^{-2}$ for $m=\pm1$ under $E_2$ modulation. With the temporal waveform fixed, the spatial modulation profile controls both the momentum scale of the carrier splitting and which sideband pair first radiates at the zone center, thereby dictating the responses of the quality factors.

\medskip\noindent\textit{Temporal control of sideband radiation.}---
With the $B_1$ spatial profile in Fig.~\ref{fig:2}(c) fixed, we add a second temporal harmonic to obtain $h(t)=\cos(\Omega t)+\beta\cos(2\Omega t)$ [Fig.~\ref{fig:4}(a)]. The fundamental and second temporal harmonics have modulation amplitudes $\eta$ and $\eta\beta$, respectively, so $\beta$ controls the relative strength of the added temporal harmonic. This weak addition reorganizes the polarization singularities in the $m=\pm2$ sidebands [Figs.~\ref{fig:4}(c) and \ref{fig:4}(d)]. For the fixed $B_1$ profile, the combined symmetry
$(C_6\,\vert\,T/2)$ requires $h(t+T/2)=-h(t)$ to compensate the spatial sign change under $C_6$. The added $2\Omega$ component violates this condition. Both waveforms retain the same purely spatial $C_{3v}$ symmetry, generated by $C_3$ rotation and reflection across the chosen $xz$ plane.
The branch evolving from the parent $B_1$ mode therefore retains $C_3$ eigenvalue $+1$, which differs from those of the transverse radiation channels at $\Gamma$. The central zeroth-order radiation zero consequently persists.

Since both tones share the $B_1$ profile, each conversion in Fig.~\ref{fig:4}(b) interchanges $B_1$ and $A_1$ [Table~\ref{tab:coupling}]. Two successive $\Omega$ steps, $0\rightarrow\pm1\rightarrow\pm2$, yield a $B_1$ component at order $\eta^2$ via the intermediate $A_1$ sidebands. A direct $2\Omega$ step, $0\rightarrow\pm2$, yields an $A_1$ component at order $\eta\beta$. Since $A_1$ and $B_1$ transform identically under the retained $C_3$ rotation and mirror, the residual symmetries allow both contributions within the same sideband. Using the far-field basis functions in Eq.~\eqref{eq:local_far_fields}, the leading expansion near $\Gamma$ is
\begin{equation}
\begin{aligned}
\mathbf d_{\pm2}(\mathbf k_\parallel) \simeq{}
&\eta^2 a_{\pm2,B_1}\mathbf f_{B_1}^{(2)}(\mathbf k_\parallel)+\eta\beta a_{\pm2,A_1}\mathbf f_{A_1}^{(1)}(\mathbf k_\parallel) +\cdots .
\end{aligned}
\label{eq:two_tone_far_field}
\end{equation}
The complex coefficients $a_{\pm2,B_1}$ and $a_{\pm2,A_1}$ describe the two paths.
Even a weak second temporal harmonic can dominate sufficiently close to $\Gamma$ because its contribution is linear in momentum.

For $\beta=0$, the quadratic term recovers the central winding $q=-2$ of the single-tone $B_1$ modulation in Fig.~\ref{fig:2}. A nonzero linear coefficient changes the local winding to $q=+1$ on a sufficiently small loop around $\Gamma$. In the displayed near-$\Gamma$ region, the circular components of Eq.~\eqref{eq:two_tone_far_field} give two sets of three \ensuremath{C} points related by $C_3$ rotations. Each \ensuremath{C} point carries $q=-1/2$, so the central zero and six \ensuremath{C} points have total charge $-2$ on an enclosing contour.
This charge arrangement is a temporal generalization to the previous static spatial $C_{6v}$-to-$C_{3v}$ symmetry reduction~\cite{Yoda2020,WangX2023,ChiangChern2025}. Specifically, varying the temporal waveform produces the charge splitting in individual Floquet sidebands through direct and sequential conversion at a fixed spatial modulation profile.
In both the $m=-2$ and $m=+2$ polarization maps [Figs.~\ref{fig:4}(c) and \ref{fig:4}(d)], the six \ensuremath{C} points occupy distinct momenta around $\Gamma$, with alternating three of which exhibiting opposite handedness.

Although the two sidebands share the same threefold organization, their splitting occurs on markedly different momentum scales, with the $m=-2$ \ensuremath{C} points farther from $\Gamma$.
These different splitting scales follow from the balance between the linear and quadratic terms in Eq.~\eqref{eq:two_tone_far_field}, which gives \mbox{$r_{\mathrm C}\!\simeq\!K_{\pm2}(\Omega)|\beta/\eta|$}.
Here, $r_{\mathrm C}$ is the distance from a \ensuremath{C} point to $\Gamma$ in the normalized momentum coordinates of the polarization maps, and $K_{\pm2}(\Omega)=|a_{\pm2,A_1}/a_{\pm2,B_1}|$ is the ratio of the direct and sequential conversion coefficients in these coordinates. Both coefficients depend on the sideband frequency and on the spatial overlaps between the harmonic fields coupled by the modulation, with sequential conversion also involving the intermediate harmonic at $\omega_{\mathrm F} \pm \Omega$. At both modulation frequencies, the calculated radii grow linearly with $|\beta/\eta|$ over the range shown in Fig.~\ref{fig:4}(e). The larger $K_{-2}$ accounts for the larger splitting of the negative sideband at the same $|\beta/\eta|$.

\medskip\noindent\textit{Conclusion.}---
We have shown how spatiotemporal symmetry shapes the radiation and polarization singularities of the harmonics of Floquet resonances in PhC slabs. Changing the spatial modulation profile modifies the polarization winding across harmonics and can split the carrier vortex into chiral half charges.
These changes are governed by the harmonic symmetries and conversion pathways that set the leading radiative orders, and hence the modulation strength scaling of the carrier and sideband radiative quality factors.
At a fixed spatial profile, adding a second temporal harmonic can reduce the combined spatiotemporal symmetry and reorganize sideband polarization singularities through interference between direct and sequential conversion paths.
By linking harmonic symmetries, conversion pathways, and polarization singularities, these findings extend the symmetry-based description of BIC radiation topology to periodically driven photonic structures.

\section{Acknowledgments}
We thank John B. Pendry, Mordechai Segev, Zetao Xie, and Xudong Zhang for helpful discussions.
Y.~Y. acknowledges the support from the National Natural Science Foundation of China Excellent Young Scientists Fund (12222417), the Hong Kong Research Grants Council through the General Research Fund (17300525), Early Career Scheme (27300924), Collaborative Research Fund (C7015-24GF and C7017-25E), and Areas of Excellence Scheme (AoE/P-604/25-R), the Guangdong Provincial Quantum Science Strategic Initiative (GDZX2404005), the Startup Fund of The University of Hong Kong, Ms.~Belinda Hung, the Asian Young Scientist Fellowship, the Croucher Foundation through the Tak Wah Mak Innovation Award, the New Cornerstone Science Foundation through the Xplorer Prize, and the Alibaba DAMO Academy Young Fellow Award.
S.~Z. acknowledges the support from the New Cornerstone Science Foundation, the Hong Kong Research Grants Council (AoE/P-502/20, STG3/E-704/23-N, and 17309021), and the Guangdong Provincial Quantum Science Strategic Initiative (GDZX2204004 and GDZX2304001).

\bibliography{references}

\end{document}